\documentclass[10pt,conference]{IEEEtran}

\usepackage{cite}
\usepackage{url}
\usepackage{amsmath,amssymb,amsfonts}
\usepackage{algorithmic}
\usepackage{graphicx}
\usepackage[dvipsnames]{xcolor}
\usepackage[final]{microtype}
\usepackage[italic]{mathastext}
\usepackage{libertine}
\usepackage[T1]{fontenc}
\usepackage{textcomp}
\usepackage[varqu,varl]{zi4}

\usepackage{array}
\usepackage{tabularx}
\usepackage{booktabs}
\usepackage{multirow}
\usepackage{subcaption}
\usepackage{xcolor}

\begin{document}

\title{Differential Architecture: A Workload Characterization-Driven Approach to GPU Product Differentiation}


\author{
\IEEEauthorblockN{Haiyue Ma}
\IEEEauthorblockA{\textit{Electrical and Computer Engineering}\\
\textit{Princeton University}\\
Princeton, NJ, USA\\
\texttt{hm1@princeton.edu}}
\and
\IEEEauthorblockN{August Ning\textsuperscript{$\ddagger$}}
\IEEEauthorblockA{\textit{EcoCloud}\\
\textit{EPFL}\\
Lausanne, Switzerland\\
\texttt{august.ning@epfl.ch}}
\and
\IEEEauthorblockN{David Wentzlaff}
\IEEEauthorblockA{\textit{Electrical and Computer Engineering}\\
\textit{Princeton University}\\
Princeton, NJ, USA\\
\texttt{wentzlaf@princeton.edu}}
}

\maketitle
\begingroup
\renewcommand{\thefootnote}{$\ddagger$}
\footnotetext{Work done while at Princeton University.}
\endgroup

\begin{abstract}
GPU developments have seen a trend of adding more resources each generation, with recent designs leaning heavily toward AI-specific features.
However, the same chip still serves diverse workloads including scientific computing, finance, graphics, and other domains with very different hardware demands, bringing severe market contention as AI buyers exhaust the supply. 
While product differentiation attempts to address this tension, current industry practices are mostly ad-hoc or rely on features targeting specific workloads.

Our key insight is that GPU workloads have \textbf{distinct} demands on \textbf{generic} hardware resources, making product differentiation generalizable without tuning workload-specific features. We characterize representative GPU workloads on three resources: compute capability, DRAM bandwidth, and cache bandwidth, and search for each workload's \textbf{triple point}, the minimal hardware configuration that preserves close-to-original performance, visualized as a 3D vector. Triple points show workloads' distinct bottlenecks and are consistent across input variations.
We further propose an extended-roofline analytical performance model for regular throughput workloads, validated against simulation, which directly derives triple points and enables large-scale, cross-workload analyses that are infeasible to simulate.

Building on the characterization, we present Differential Architecture, a bottom-up GPU design methodology for tuning the mix of generic resources for product differentiation. We formulate the problem as a constrained optimization on the 3D bottleneck space, with case studies on compute- vs. memory-bound workloads, and show how the implications can improve manufacturing yield with defect-aware floor planning.
\end{abstract}

\section{Introduction}
\label{sec:introduction}

\begin{figure}[t]
    \centering
    \includegraphics[width=0.95\linewidth, trim=0cm 0.5cm 0cm 0cm, clip]{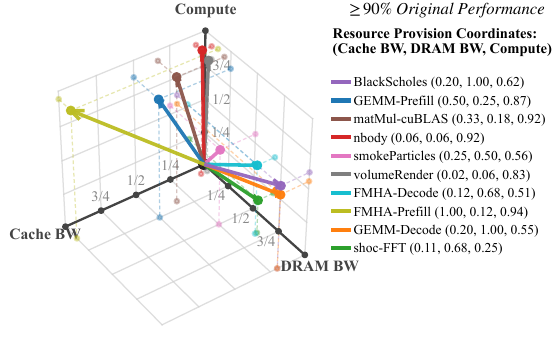}
    \caption{Triple-point vectors for ten representative GPU workloads listed in Table~\ref{tab:workloads}. Vectors point to minimal hardware configurations in (cache bandwidth, DRAM bandwidth, compute) coordinates that maintain $\geq 90\%$ of original performance on simulated A100. Longer projection on an axis means the workload requires more of that resource.}
    \label{fig:vectors_overlay}
\end{figure}

Graphics Processing Units (GPUs) are designed as throughput-oriented architectures for large-scale, highly parallel workloads with regular computational patterns.
Traditionally, the dominant design principle in GPU development has been \emph{more is better}: each new generation adds throughput, bandwidth, and capacity resources, uniformly improving performance across a variety of workloads. Recent generations lean heavily toward AI-specific additions such as Tensor Cores (Systolic Arrays) and low-precision floating-point units. However, the same underlying chip still serves other high-demand GPU workloads including scientific computing, gaming, and finance with different hardware resource demands. This one-size-fits-all design strategy creates market contention as AI buyers easily exhaust GPU supply, leaving the rest of the market with limited options. \emph{Product differentiation} addresses this problem by deliberately limiting features one market requires, so the resulting chip is no longer attractive to that market and becomes available to the others.

The semiconductor industry has existing practices for product differentiation, which fall into two main categories. Post-manufacturing down-binning repurposes chips with defects for lower-end use cases, such as NVIDIA's A30~\cite{a30} and Apple's M1 series~\cite{applem1}. Workload-specific differentiation includes NVIDIA's LHR graphics cards that limit hash rates to discourage cryptocurrency mining~\cite{nvidia-lhr-2021} to explicitly make them available for the gaming market.
These strategies help companies reduce manufacturing waste and attract customers with varying demands and purchasing power, but they either differentiate only the workloads with specific features, or scale down resources altogether and still target similar types of workloads. 


Our key insight is that workloads have distinct combinations of bottlenecks on \emph{common} hardware resources that exist in every GPU, and characterizing the mixture ratio of these resources enables generic product differentiation designs. We focus on three dimensions of GPU hardware resources: compute capability, DRAM bandwidth, and cache bandwidth, to capture a representative set of throughput bottlenecks. Prior workload-characterization studies have analyzed program intrinsics or microarchitecture-independent properties~\cite{eeckhout2005exploiting,shao2013isa,bai2023archexplorer}, but few have directly connected workload characteristics to product differentiation decisions. We quantify how workloads occupy different regions in this 3D bottleneck space, and discuss the implications on architecture design with these results.

We sweep the three hardware dimensions on AccelSim~\cite{khairy2020accel} simulations of ten representative GPU workloads on AI, scientific computing, finance, and gaming/graphics (Figure~\ref{fig:vectors_overlay}, Section~\ref{sec:empirical_characterization}). We identify each workload's \textbf{triple point}, the minimal hardware resource configuration at which the workload still achieves close-to-original performance (90\% in our experiments), where further cuts in any of the three resources degrade performance below the threshold. We visualize each triple point as a 3D vector from the origin and show: 1) workloads pointing in different directions indicate that they require distinct resource combinations and are differentiable (Section~\ref{sec:vectors}); 2) each workload's input variations cluster in similar directions, showing that the triple-point direction is an inherent workload property (Section~\ref{sec:input_robustness}); and 3) the distinct shape of iso-performance contour surface for each workload visualizes how performance drops with multiple resource cuts (Section~\ref{sec:contour}).

Searching for triple points with simulation incurs substantial machine and engineering cost of sweeping thousands of configurations. We further present an extended-roofline analytical model that derives triple point analytically (Section~\ref{sec:analytical_model}). 
With validation against simulation results, we use the analytical model to  analyze large-scale workloads that would be infeasible to simulate.
Building on the characterization, we present \textbf{Differential Architecture}, a systematic methodology for designing separate GPU product lines with different mixtures of generic hardware resources. 
We formulate the design problem as a constrained optimization on the 3D bottleneck space: given an upper-bound performance constraint on one set of workloads, maximize the performance of another within the derived hardware budget. Case studies (Section~\ref{sec:design_implications}) show application of Differential Architecture on limiting a single workload and a composite of workloads while optimizing another.

Finally, we discuss how the characterization and the design strategies can help with manufacturing decisions (Section~\ref{sec:implementation}), with a case study on building a single chip floor plan to produce two product lines targeting compute-bound versus memory-bound workloads, increasing the yield at early manufacturing stages with high defect rates, which saves manufacturing costs.

\textbf{Our main contributions are:}
\begin{itemize}
    \item \textbf{Workload characterization for product differentiation:} We identify distinct combinations of inherent hardware bottlenecks of representative GPU workloads on generic throughput resources, which can guide product differentiation designs.
    \item \textbf{Cross-workload analytical model:} We extend the roofline model to quickly derive each workload's resource demands. The model applies across workloads and is validated against the simulator.
    \item \textbf{Constrained-optimization design methodology:} We formalize product differentiation as a constrained optimization on the bottleneck space, with case studies for single-workload and composite-workload differentiation.
    \item \textbf{Defect-aware manufacturing implications:} We show how characterization-driven floor planning yields two differentiated product lines from a single die with high defect rate to improve yield and reduce manufacturing cost.
\end{itemize}


\section{Background and Related Work}
\label{sec:related_work}

We review existing product differentiation practices and their limitations, and compare current workload characterization approaches and identify how ours are directly connected to informing product differentiation decisions.

\subsection{Product Differentiation in Practice}
\label{sec:related_work_product_diff}

\textbf{Workload-specific differentiation} targets applications that demand different types of resources. Examples include NVIDIA's GeForce RTX series~\cite{nvidia_rtx_series} for gaming, data center GPUs~\cite{nvidia_datacenter_series} for ML and HPC, and DRIVE AGX series~\cite{nvidia_selfdriving_series} for autonomous driving. Market contention still occurs because some products are universally good at multiple workloads: with the B100 chip~\cite{b100_whitepaper} sold out~\cite{b100_sold_out} due to high-end AI demand, so customers turn to RTX products with parallel computing capabilities, creating additional GPU shortage for gamers~\cite{nvidia_warns_gamer_shortage}. NVIDIA's Lite Hash Rate (LHR) product line~\cite{nvidia-lhr-2021} is a sharper example. NVIDIA deliberately limited the hash rate of LHR chips to make them unattractive to cryptocurrency miners and preserve supply for gamers, while launching a parallel CMP Hx product line~\cite{nvidia-cmp-2021} for miners with no display outputs and operating voltage tuned for hashing efficiency~\cite{nvidia-cmp-2021,ga100-techpowerup,ga102-techpowerup}. While effective, these strategies rely on tuning specific hardware units, and only work for individual workloads.


\textbf{Same-type down-scaling} repurposes chips to target lower-end use cases of the same workload class. Down-binning is an \textbf{ad-hoc response} to yield imperfections: chips with minor defects can be sold as lower performance product tiers, as in NVIDIA's A30~\cite{a30} (a binned A100~\cite{a100_whitepaper}), Apple's 7-core vs 8-core M1 variants~\cite{applem1}, and Intel's SKU differentiation~\cite{intel_sku, intel_ecc}.
AMD's MI300 series~\cite{mi300_details, lohNextEraChiplet2023} uses combinations of chiplets to derive MI300A and MI300X with the same memory interface die for different scales of workloads. These variations maintain similar resource ratios and target workloads with different resource scales. 

\textbf{Architectural-first design} has been proposed for policy compliance~\cite{ning2025chip}, which performs LLM inference design-space exploration under U.S. advanced computing sanctions and discusses how to scope policies to restrict AI while preserving gaming performance. While we share the broader vision of shaping generic hardware resource mix at design time to differentiate workloads, ~\cite{ning2025chip} is policy-driven and LLM-centric, and ours is market-driven and characterizes diverse GPU workloads (LLM, HPC, finance, graphics) within a common bottleneck space.




\subsection{Workload Characterization}
\label{sec:related_work_workload_characterization}
We summarize current workload characterization approaches and show how ours are directly connected to informing product differentiation decisions.

\textbf{Roofline models.} The classic roofline 
model~\cite{williams2009roofline} derives a workload's arithmetic intensity to categorize it as compute- or memory-bound.
Cache-aware extensions to the roofline model~\cite{ilic2014cacheaware, cabezas2014extending, yang2020hierarchical} add traffic seen at each cache level, include microarchitectural constraints, or expand to GPU memory hiearchies. While effective, these models share two limitations for our purposes: first, cache bandwidth is treated as a dependent variable of arithmetic intensity rather than an independent throughput axis; second, the models only describe a workload's position on the ceiling but do not derive the minimal hardware configuration that just supports that position, which is what we need to provision differentiated products. 

\textbf{Cycle-level simulation.} GPU simulators such as 
AccelSim~\cite{khairy2020accel} provide cycle-level fidelity, which we use in our characterization. But performance simulators return runtime for a given (workload, hardware) pair, and deriving minimal resource configuration for a performance target requires exhaustive search within the design space. This could take thousands of sweeps (8,000+ in our experiments) and is infeasible for production-scale workloads where a single run could take days. 

\textbf{Workload-specific analytical models.} Recent analytical models~\cite{zhang2023llmcompass, huang2024mind, gerogiannis2025deca} derive hardware bottlenecks much faster than simulation, but they are specialized to LLM workloads. Their abstractions do not transfer to FFT, N-body, or graphics workloads, and cannot be used to compare resource demands across different workload categories that product differentiation needs to reason about.

\textbf{Microarchitecture-independent characterization.} Prior work on ISA-independent and microarchitecture-independent characterization~\cite{eeckhout2005exploiting, shao2013isa} distills intrinsic program properties such as instruction mix and reuse distance. ArchExplorer~\cite{bai2023archexplorer} uses automatic bottleneck analysis to guide design-space exploration with fewer simulations. Other characterization work has focused on large-scale, regular workloads such as HPC and ML~\cite{balaprakash2013exascale, gomez2023evaluating, jain2022workload, bang2020hpc}. These approaches describe what the program does, but do not map directly to hardware provisioning. 

We use our extended-roofline analytical model to connect program characteristics to hardware provisioning for product differentiation. Backed by the cycle-level simulations, our model gives us a characterization that is fast, concrete, intuitive, and generic across workloads.
\section{Empirical Characterization}
\label{sec:empirical_characterization}
In this section, we characterize representative GPU workloads' resource demands of compute, DRAM bandwidth, and cache bandwidth. These dimensions are not intended as an exhaustive set, but representatives of major throughput resources, which minimizes characterization complexity while exposing meaningful cross-workload differentiation.
Using AccelSim~\cite{khairy2020accel}, a cycle-level simulator, we show that workloads have different bottleneck signatures (distinct combinations of hardware resources demands) which stay consistent across input parameter variations, and visualize performance changes across resource cuts and interactions between different bottlenecks.

\subsection{Setup}
\label{sec:setup}
\textbf{Simulator.} We obtain results presented in this section from AccelSim~\cite{khairy2020accel}, a cycle-level GPU simulator with fine-grained microarchitectural details. We set the ceiling of hardware resources to be equal to the NVIDIA A100 GPU~\cite{a100_whitepaper} and reduce selected resources to search the hardware design space. We trace each workload on a real A100 under NVBit~\cite{nvbit}, a dynamic binary instrumentation framework for NVIDIA GPUs, and record the SASS instruction stream to be replayed.

\begin{table*}[t]
    \centering
    \caption{Workloads.}
    \label{tab:workloads}
    \small
    \begin{tabular}{llll}
    \hline
    Workload & Domain & Pattern & Default workload size \\
    \hline
    GEMM-Prefill~\cite{nvidia2017cutlass} (QKV) & LLM / Generic ML & Dense GEMM, large M; compute\&L2-bound & seqQ$=$seqKV$=$4k, h$=$4k \\
    GEMM-Decode~\cite{nvidia2017cutlass} (QKV) & LLM & Skinny GEMM, small batch/M; DRAM-bound & batch$=$1, seqKV$=$4k, h$=$4k \\
    FMHA\textsuperscript{$\dagger$}-Prefill~\cite{nvidia2017cutlass} & LLM & Attention, large M; compute\&L2-bound & seqQ$=$seqKV$=$4k, h$=$4k\\
    FMHA\textsuperscript{$\dagger$}-Decode~\cite{nvidia2017cutlass} & LLM & Attention, small M; compute\&DRAM-bound & seqQ$=$1, seqKV$=$4k, h$=$4k \\
    matrixMulCUBLAS~\cite{cuda_samples} & Linear Algebra & cuBLAS SGEMM, non-TC; compute\&L2-bound & M$=$640, N$=$480, K$=$320 \\
    nbody~\cite{cuda_samples} & Scientific - Physics & $O(N^3)$ all-pairs gravity, FMA; compute-bound & 24,576 bodies\\
    shoc-FFT~\cite{shoc} & Scientific - Signals & 512-pt complex FFTs; DRAM-bound & 96 MB, 512-point FFTs \\
    BlackScholes~\cite{cuda_samples} & Finance & Streaming option pricing; mixed & 4M options priced per kernel \\
    smokeParticles~\cite{cuda_samples} & Graphics - Gaming & Radix-sort-dominant particle sim; mixed & 65{,}536 particles \\
    volumeRender~\cite{cuda_samples} & Graphics - Medical & Ray marching over 3D texture; compute-bound & $32^3$ volume rendered \\
    \hline
    \end{tabular}
    \\[2pt]
    \raggedright
    \footnotesize \textsuperscript{$\dagger$}FMHA: Fused Multi-Head Attention.
\end{table*}

\textbf{Workloads.} We characterize ten GPU workloads, covering domains of Machine Learning (with a focus on LLMs), scientific computing, finance, and gaming/graphics as listed in Table~\ref{tab:workloads}. The General Matrix Multiplication (GEMM) and Fused Multi-Head Attention (FMHA)~\cite{dao2022flashattention, dao2023flashattention, shah2024flashattention} workloads are highly optimized kernels from the CUTLASS library~\cite{nvidia2017cutlass}, with selected representative shapes for LLM prefill and decode. The FFT workload comes from the SHOC benchmark~\cite{shoc}. The rest are from the NVIDIA CUDA Samples suite~\cite{cuda_samples}. All binaries are compiled under CUDA 12.8 and run unmodified. For SHOC and CUDA Samples workloads we use the default input parameters from the benchmarks. For CUTLASS benchmarks, we choose the input arguments to achieve high GPU utilization and similar bottleneck signatures as workload shapes in real-world models, yet with manageable simulation time. We have validated the characteristic similarities between large-scale kernels and small-scale ones we use in our experiments by profiling their resource utilizations with NSight Compute~\cite{nsight-compute} on real A100 GPUs. 

\textbf{Hardware knobs.} We take the NVIDIA A100 GPU's resource configurations as the amount of resources at the ceiling. For each of the three hardware resources, we use a microarchitectural knob in the simulator that only changes the amount of targeted resource, representing a feasible tweak in the hardware design without implying any complicated architectural changes.

\begin{itemize}
    \item \textbf{Compute: } Reduces the number of SM cores (AccelSim knob: \texttt{gpgpu\_n\_cluster}), similar to how manufacturers down-bin chips. Finer-grained alternatives such as disabling SP/INT pipelines or shrinking issue width break AccelSim's core-level scheduler design assumptions. 

    \item \textbf{DRAM bandwidth: } Reduces the DRAM bus width (AccelSim knob: \texttt{gpgpu\_dram\_buswidth}). AccelSim models DRAM traffic by aggregating throughput, so narrowing the bus reduces total throughput without increasing packet counts or queue occupancy. 

    \item \textbf{Cache bandwidth: } We implemented a new knob in AccelSim which caps L2-to-interconnect responses to one every $N$ cycles. Existing AccelSim has no native L2-bandwidth knob that matches the abstraction we want; \texttt{l2\_data\_port\_width} is constrained to a small set of divisor values and changes L2 packet behaviors.
\end{itemize}

Within compute, sub-core knobs such as tensor vs. vector and floating-point bitwidth are viable for separating specific workload pairs such as LLM/HPC. We choose to be at the SM granularity because it maps directly to existing core binning practices, and avoids microarchitectural changes to schedulers and issue logic that complicate the abstraction. Sub-core compute differentiation is complementary and an interesting direction for future work.

\subsection{Workload Bottleneck Signatures}
\label{sec:vectors}
To better understand and compare different workload's bottlenecks, we define \textbf{triple point}, which is the hardware configuration with the smallest provisioning of each resource at which the workload still meets performance threshold ratio $\rho$ relative to the performance of the workload running on the native hardware configuration.

We set the ceiling of resources to be equal to the A100 GPU, and search for the triple point by sweeping through different hardware resource cut depths within the search space in simulation, decreasing each resource until the performance drops below the threshold. If multiple configurations compete for the minimum, we select the one with performance closest to $\rho$.

To visualize, we render each workload's triple point as a 3D vector from the origin to the resource requirements for compute, DRAM bandwidth, and cache bandwidth. A longer projection on one axis means the workload requires more of that resource. We can then compare workloads' bottleneck differences by the angle between their vectors. Two workloads with similar bottleneck combinations have vectors pointing in similar directions (small angle between vectors), while workloads with orthogonal bottleneck requirements have large angle between vectors.

Figure~\ref{fig:vectors_overlay} shows triple-point vectors for GPU workloads at $\rho = 0.9$. Many point in distinct directions, confirming that workloads have different bottleneck combinations. Nbody and volumeRender are purely compute bound, indicating their inherent characteristics on high arithmetic intensity. Gemm-prefill and matMul-CUBLAS are both compute and L2 bandwidth bound, which comes from the high rate of inter-SM sharing for tiled matrix multiplication. FMHA-prefill is more severely limited by cache bandwidth. Decode (both GEMM and FMHA), BlackScholes, and shoc-FFT are relatively DRAM bandwidth bounded. smokeParticles is a workload bounded on mixed resources, which comes from the combination of high arithmetic intensity and high data movement. The large angle between, e.g., Gemm-prefill and FFT, directly reflects their orthogonal bottleneck requirements: compute-bound versus DRAM-bound. 

We chose $\rho = 0.9$ as a balanced point that best characterizes workload differentiation. We also tested other $\rho$ values: at higher $\rho$ (e.g. 0.99), the allowable cut space is narrow and workload triple points are still clustered near the baseline without enough headroom to reveal their distinct bottleneck combinations. At lower $\rho$ (e.g. 0.8), vector directions are consistent with 0.9, but magnitudes shrink, which no longer represents "close-to-original" performance.

\subsection{Workload Input Variation}
\label{sec:input_robustness}

\begin{figure*}[t]
    \centering
    \begin{subfigure}{0.25\textwidth}
        \centering
        \includegraphics[width=\linewidth, trim=0cm 0.5cm 0cm 0cm, clip]{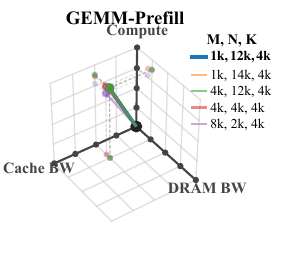}
        \caption{Gemm-Prefill (varying $M$, $N$, $K$).}
        \label{fig:per_binary_prefill}
    \end{subfigure}\hfill
    \begin{subfigure}{0.254\textwidth}
        \centering
        \includegraphics[width=\linewidth, trim=0cm 0.5cm 0cm 0cm, clip]{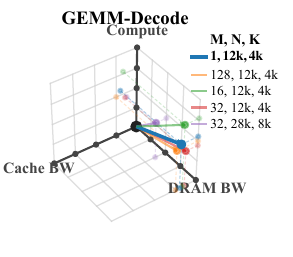}
        \caption{Gemm-Decode (varying batch $M$ and shape).}
        \label{fig:per_binary_decode}
    \end{subfigure}\hfill
    \begin{subfigure}{0.23\textwidth}
        \centering
        \includegraphics[width=\linewidth, trim=0cm 0.5cm 0cm 0cm, clip]{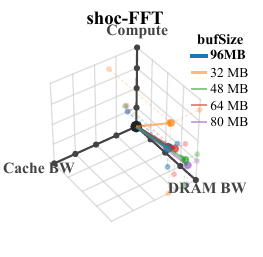}
        \caption{shoc-FFT (varying buffer size from 32 to 96\,MB).}
        \label{fig:per_binary_fft}
    \end{subfigure}
    \begin{subfigure}{0.24\textwidth}
        \centering
        \includegraphics[width=\linewidth, trim=0cm 0.5cm 0cm 0cm, clip]{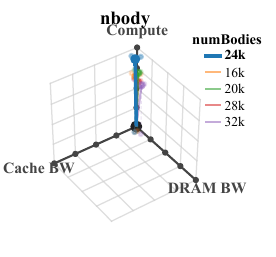}
        \caption{nbody (varying number of bodies from 16K to 32K).}
        \label{fig:per_binary_nbody}
    \end{subfigure}\hfill
    \caption{Triple-point vectors for input variants of four representative workloads ($\rho = 0.9$). Bolded vectors are those from Figure~\ref{fig:vectors_overlay}, and light ones are added variations. For every workload, the variants cluster in similar directions, indicating that the bottleneck signature is an inherent property of the workload rather than a particular input shape.}
    \label{fig:per_binary_all}
\end{figure*}

\begin{figure*}[t]
    \centering
    \begin{subfigure}{0.245\textwidth}
        \centering
        \includegraphics[width=\linewidth, trim=0cm 0.5cm 0cm 0cm, clip]{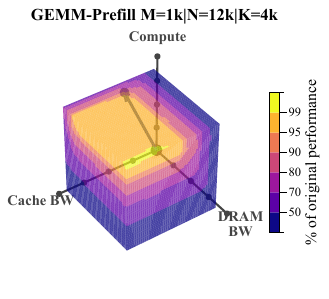}
        \caption{Gemm-prefill.}
        \label{fig:contour_prefill}
    \end{subfigure}\hfill
    \begin{subfigure}{0.245\textwidth}
        \centering
        \includegraphics[width=\linewidth, trim=0cm 0.5cm 0cm 0cm, clip]{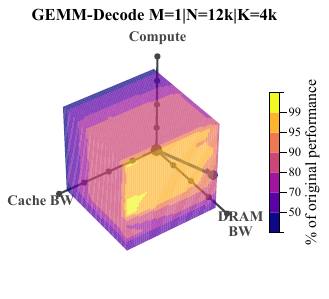}
        \caption{Gemm-decode.}
        \label{fig:contour_decode}
    \end{subfigure}\hfill
    \begin{subfigure}{0.245\textwidth}
        \centering
        \includegraphics[width=\linewidth, trim=0cm 0.5cm 0cm 0cm, clip]{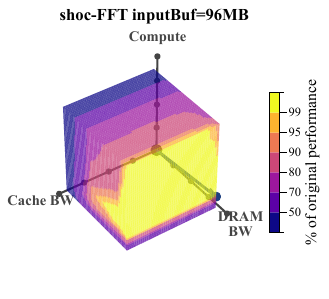}
        \caption{shoc-FFT.}
        \label{fig:contour_fft}
    \end{subfigure}\hfill
    \begin{subfigure}{0.245\textwidth}
        \centering
        \includegraphics[width=\linewidth, trim=0cm 0.5cm 0cm 0cm, clip]{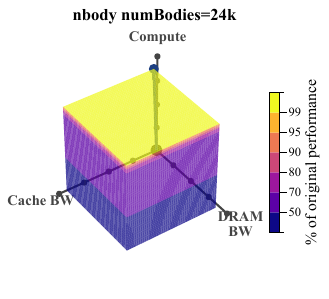}
        \caption{nbody.}
        \label{fig:contour_nbody}
    \end{subfigure}
    \caption{Iso-performance contour surfaces for four representative workloads, with $\rho = 0.9$ triple-point vector from Figure~\ref{fig:vectors_overlay}. Contour lines show $\rho \in \{0.5, 0.6, 0.7, 0.8, 0.9, 0.95, 0.99\}$ relative to performance on simulated A100. Simulated configurations include each resource at 8 different cut depths from baseline to $1/8$, and finer-grained points on each surface are interpolated between simulated data points.}
    \label{fig:contour_all}
\end{figure*}

Here we show that the workload's bottleneck signature (represented by the triple-point vector) reflects an inherent property of the workload rather than one particular input shape. Among the ten workloads we pick four representative ones with different bottlenecks for the following analysis: Gemm-prefill, Gemm-decode, nbody, and shoc-FFT. We vary the input arguments across practical ranges and plot each variant's triple-point vector in Figure~\ref{fig:per_binary_all}. The vectors for five input variants of each workload show that different input shapes to the same workload only slightly shift the triple points but still reside in a similar space. 

\textbf{Gemm-prefill}: Variants of M, N, K are primarily compute-bound and L2 bandwidth bound since the matrix multiplication has high inter-SM sharing.

\textbf{Gemm-decode}: Variants are primarily DRAM-bound and secondarily compute-bound. While arithmetic intensity is low and a roofline-style analysis would suggest DRAM-bound only, in our experiments, cutting number of cores as a proxy for compute also throttles issue throughput which reduces occupancy, thus the compute bottleneck. 

\textbf{nbody}: Variants of number of bodies are always compute-bound with high arithmetic intensity.

\textbf{shoc-FFT}: Most variants are heavily DRAM-bound. As the input buffer size decreases, smaller buffers shift to compute-bound (32MB), because the working set is small enough to fit within L2, which reduces DRAM traffic.

\subsection{Hardware Configuration Variation}
\label{sec:contour}

The triple-point vectors in Section~\ref{sec:vectors} and Section~\ref{sec:input_robustness} identify each workload shape's best hardware resource configuration at a single performance threshold ($\rho = 0.9$). This captures the workload's overall bottleneck direction but hides two pieces of information: how performance degrades continuously with deeper cuts, and how the resource cuts interact when applied together. Here we investigate both by varying the hardware resource cut depths and visualizing iso-performance contour surfaces for each workload.

For each of four representative workloads (Gemm-prefill, Gemm-decode, nbody, shoc-FFT) with inputs in Table~\ref{tab:workloads}, we simulate three surfaces of the compute, DRAM bandwidth, cache bandwidth cube. On each surface, one axis is fixed at the A100 configuration and the other two are swept through different cut depths from baseline to $1/8$ of resource. 

Figure~\ref{fig:contour_all} shows iso-performance contour lines for each workload, with $\rho = 0.9$ triple-point vector from Figure~\ref{fig:vectors_overlay} for reference. Finer-grained points on each surface are interpolated between simulated data points.


\textbf{Gemm-prefill}: dually bounded by compute and cache bandwidth; further cutting DRAM bandwidth shows minimal performance degradation.

\textbf{Gemm-decode}: Mostly DRAM bandwidth bound with slightly lower performance drop speed with deeper cuts. 

\textbf{nbody}: heavily compute-bound, cutting cache and DRAM bandwidth has minimal performance degradation.

\textbf{shoc-FFT}: Heavily DRAM bandwidth bound. It is worth noting that the performance increases slightly with shallow compute cuts (with high DRAM bandwidth), because less concurrent issues relieve contentions within the memory system which speeds up DRAM traffic processing.
\section{Analytical Performance Model}
\label{sec:analytical_model}

In Section~\ref{sec:empirical_characterization} we measured each workload's triple point and iso-performance contours empirically with simulation, which incurs high engineering effort and machine resource usage. Simulators only return workload runtime given a (hardware configuration, workload) pair, and cannot directly find the minimal hardware configuration for a given performance target. This requires searching over a large design space and iteratively approaching the performance target. The characterization in Section~\ref{sec:empirical_characterization} involves $8{,}000+$ individual AccelSim runs consuming over $10,000+$ CPU hours, even with minimal workload sizes. Simulating larger, full production-scale workloads could further bloat machine time.


To quickly analyze a wider workload space, we extend a roofline-style analytical performance model that derives each workload's bottleneck signatures. The model targets throughput-oriented workloads with regular compute and access patterns, which are the majority of GPU workloads. It directly derives triple points without having to iteratively evaluate all resource configurations, and applies across workload categories unlike existing LLM-centric analytical models~\cite{zhang2023llmcompass,huang2024mind,gerogiannis2025deca}.

Section~\ref{sec:model_description} describes the model and Section~\ref{sec:model_validation} validates it against AccelSim with workload shapes from Table~\ref{tab:workloads}. With validation, we then switch to larger-scale workloads (GPT-3 prefill and decode kernels and comparable FFT sizes) that take too long to simulate. Section~\ref{sec:sweep_sw_workload} uses the model to characterize workload bottlenecks with input variations and Section~\ref{sec:design_implications} derives hardware design implications for single- and multi-workload differentiation.

\subsection{Model Description}
\label{sec:model_description}

For throughput-oriented GPU workloads with regular compute and access patterns, we derive theoretical maximum performance based on the total number of operations and hardware capabilities, assuming full resource utilization. This is independent of software or hardware implementation: any implementation of the workload remains below this upper bound, and any implementation of the hardware (ALU- or Tensor-Core-based compute, GPU-style L2 or TPU-style scratchpad) is permitted as long as the total resource amount is the same. Variations in software implementation such as tiling strategies for Matrix Multiplication~\cite{osama2023stream} only vary in how closely performance approaches this threshold.

We define each workload by four implementation-independent dimensions:

\textbf{Input Size (IS):} number of distinct input elements to the program.

\textbf{Input Sharing Width (IW):} number of times an input element is used independently by another element.

\textbf{Output Dependency Depth (OD):} number of data-dependent steps for an output element to be calculated.

\textbf{Output Parallel Dimension (OP):} number of output elements computed independently in parallel.

We also introduce \textbf{Tile Size $\tau$}, the number of input elements processed in the same core. These dimensions map directly to the three hardware bottlenecks: compute usage is the number of operations ($OD \cdot OP$); memory-bandwidth usage is the same number of operations deduplicated by shared inputs ($OD \cdot OP / IW$); cache-bandwidth usage is the number of inputs read from the cache across cores sharing the same input ($IS \cdot IW / \tau$). The workload runtime is the maximum of the three:
\[
\mathit{Runtime} = \max\!\left(
    \frac{IS \cdot IW}{\tau \cdot \mathit{CacheBW}},\;
    \frac{OD \cdot OP}{IW \cdot \mathit{MemBW}},\;
    \frac{OD \cdot OP}{\mathit{FLOPs}}
\right)
\]

\begin{figure*}[t]
    \centering
    \includegraphics[width=0.99\textwidth]{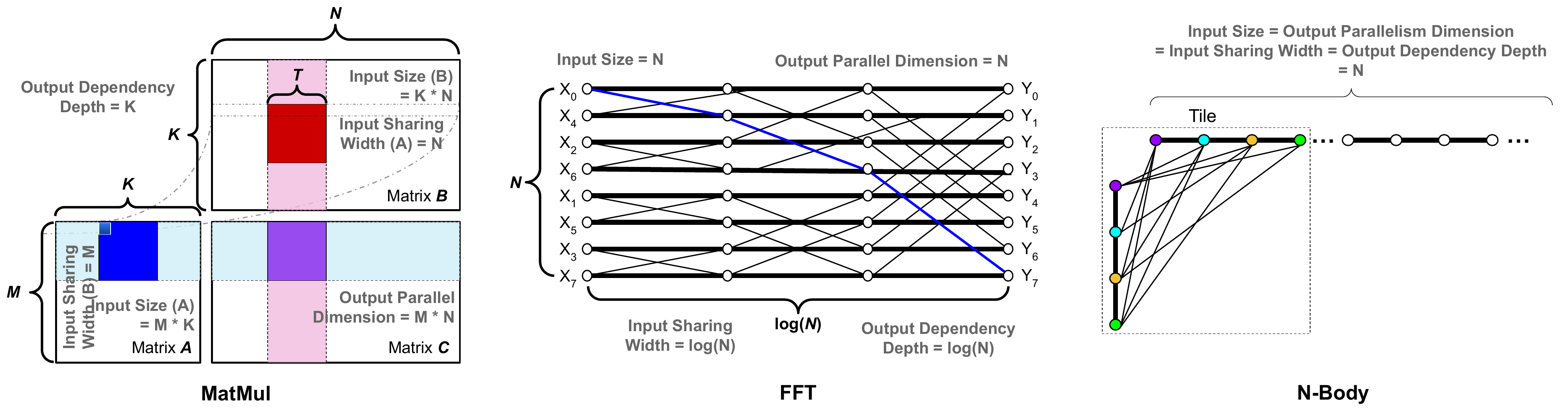}
    \caption{Workload characteristics for Matrix Multiplication (left), Fast Fourier Transform (middle), and N-Body (right).}
    \label{fig:workload_characteristics}
\end{figure*}

Table~\ref{tab:model_runtime} shows the calculation from the analytical model for Matrix Multiplication (MatMul) (including Vector Multiplication, VecMul), Fast Fourier Transform (FFT), and N-Body. The bottleneck for a given (workload, hardware) pair is the dominant term of the three. Figure~\ref{fig:workload_characteristics} visualizes the calculation from the analytical model for the workloads.


\begin{table*}[t]
    \centering
    \caption{Runtime Calculation Based on Workload and Hardware Characteristics.}
    \begin{tabularx}{\textwidth}{|>{\hsize=0.7\hsize}X|>{\hsize=0.8\hsize}X|>{\hsize=0.7\hsize}X|>{\hsize=0.75\hsize}X|>{\hsize=0.85\hsize}X|>{\hsize=0.9\hsize}X||>{\hsize=1.4\hsize}X|>{\hsize=1.7\hsize}X|>{\hsize=1.2\hsize}X|} \hline
     & \multicolumn{2}{c|}{Workload Input}&\multicolumn{2}{c|}{Workload Output}&\multirow{2}{=}{Tile Size} & \multicolumn{3}{c|}{Runtime} \\ \cline{0-4}\cline{7-9}
    Parameter & Size & Sharing Width & Dependen-cy Depth & Parallel Dimension && Global Cache (\$) Read & Memory Read & Compute \\ \hline
    Formula & IS & IW & OD & OP & $\tau$ & (IS*IW/$\tau$)/\$BW & (OD*OP/IW)/MemBW & (OD*OP)/FLOPs \\\hline\hline
    MatMul & IS(A)=M*K, IS(B)=N*K & IW(A)=N, IW(B)=M & K & M*N & $\tau$(A)=MT, $\tau$(B)=NT & (N/NT*M*K+ M/MT*N*K)/\$BW & (M*K+N*K) /MemBW & (M*N*K)/ FLOPs \\\hline
    FFT & N & log(N) & log(N) & N & 1$<=$$\tau{}$ $<=$log(N) & N*log(N)/$\tau{}$/\$BW & N/MemBW & N*log(N)/ FLOPs \\\hline
    N-Body & N & N & N & N & T & N\(^2\)/T/\$BW & N/MemBW & N\(^2\)/FLOPs \\\hline
    \end{tabularx}
    \label{tab:model_runtime}
\end{table*}

\textbf{MatMul} (left of Figure~\ref{fig:workload_characteristics}) is the basic building block of LLMs and other ML workloads. With two input matrices $A$ ($M{\times}K$) and $B$ ($K{\times}N$), the model sums the two sub-terms when computing cache and memory traffic. $A$'s Input Sharing Width is $N$ since every element in $A$ is multiplied by a row of elements in $B$; $B$'s is $M$. The Output Dependency Depth is $K$ since each output requires $K$ multiply-accumulates with different elements, and the Parallel Dimension is $M{\cdot}N$ for distinct outputs. Each input matrix can have its own Tile Size ($MT$ and $NT$), assuming each tile is processed by a single core.

\textbf{FFT} (middle of Figure~\ref{fig:workload_characteristics}) is widely used in scientific computing, image processing, and cryptography. We analyze the hardware-efficient Cooley-Tukey algorithm~\cite{fftalgo}, which has a butterfly-like data access pattern, where the calculation is first between two neighboring elements, then elements two strides away, then four strides away, etc. Both Input Size and Output Parallel Dimension are $N$ since the numbers of inputs and outputs are equal. Since there are $\log_2(N)$ steps, where each input is reused in another parallel calculation at each step, both Input Sharing Width and Output Dependency Depth are $\log_2(N)$. Tile Size for FFT is within $[1, \log_2(N)]$: since the butterfly pattern is not perfectly local, elements used may not all reside in the same core. A poorly-optimized implementation can have as low as $\tau{=}1$ if every element needed in future steps must be fetched again from the cache. A highly-optimized implementation has more locality and can reach $\tau{=}\log_2(N)$ where every element resides in the same SM, although it is impractical for large inputs. Empirically, $\tau$ is around the square root of the number of input elements originally assigned to the same core~\cite{cuFFT}.

\textbf{N-Body} (right of Figure~\ref{fig:workload_characteristics}) computes interactions between every pair of $N$ bodies. All of Input Size, Input Sharing Width, Output Dependency Depth, and Output Parallel Dimension are $N$. A brute-force implementation requires loading all elements concurrently, which does not fit on chip and causes extra cache evictions and memory accesses. We analyze the optimized implementation from NVIDIA's SDK benchmark suite~\cite{sdk_nbody_benchmark}, which uses tiling to compute a subset of interactions at a time.

We define the \textbf{analytical triple point} of a workload as the hardware configuration where all three runtime terms are equal. This is the same concept as the triple point from simulation: the design with no resource overprovisioning. The model derives it as the solution to the equation:
\[
\frac{IS \cdot IW}{\tau \cdot \mathit{CacheBW}} = \frac{OD \cdot OP}{IW \cdot \mathit{MemBW}} = \frac{OD \cdot OP}{\mathit{FLOPs}}.
\]
The analytical version is fast, deterministic, and does not require any search loop in simulation.

\subsection{Model Validation}
\label{sec:model_validation}

\begin{figure}[t]
    \centering
    \includegraphics[width=0.475\textwidth, trim=0cm 0.5cm 0cm 0cm, clip]{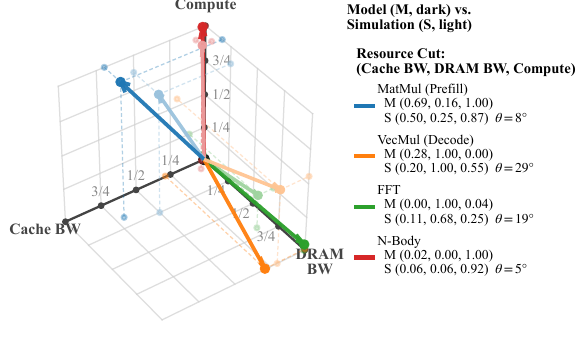}
    \caption{Model vs. simulation triple points for workloads within the A100 resource ceiling. Workloads' vector pairs form small angles, indicating similar bottleneck directions. Decode's large angle is an effect of different underlying architecture assumptions described in Section~\ref{sec:model_validation}. }
    \label{fig:model_triple_points_overlay}
\end{figure}

\begin{figure*}[t]
    \centering
    \includegraphics[width=\textwidth]{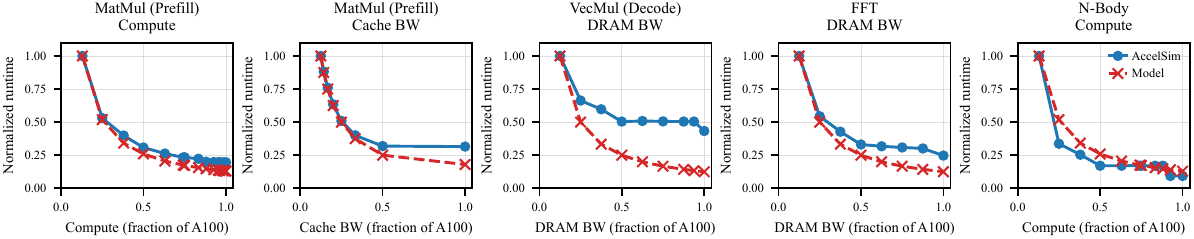}
    \caption{Normalized analytical model vs.\ simulation workload runtime for five (workload, knob) pairs as the dominant hardware resource is cut. Each curve is normalized to maximum runtime. The model's prediction agrees with the simulator's within $5.7\%$ mean absolute deviation on the four non-Decode workloads, while the Decode curve's $26\%$ gap reflects different underlying architecture assumptions described in Section~\ref{sec:model_validation} (not a model error).}
    \label{fig:model_vs_sim_runtime}
\end{figure*}

We validate the model with AccelSim on the same four representative kernels picked from Table~\ref{fig:vectors_overlay}: LLM Prefill (dense MatMul), LLM Decode (Vector Multiplication), FFT, and N-Body. Validation is performed on the \emph{direction} of the triple point vectors by measuring the angle between model and AccelSim vectors (Figure~\ref{fig:model_triple_points_overlay}), and \emph{magnitude} by comparing derived workload runtimes (Figure~\ref{fig:model_vs_sim_runtime}).

\textbf{Vector directional validation.} Figure~\ref{fig:model_triple_points_overlay} shows the analytical model-derived and AccelSim-derived triple-point vectors with A100 resource ceiling. Here we focus on \emph{direction} because the model targets peak performance while AccelSim targets $0.9{\times}$ performance.

The two sources align on vector directions across the workloads. MatMul and N-Body only have pairwise angles of $8^\circ$ and $5^\circ$ respectively, indicating high confidence of the model's predictions. FFT's angle is slightly larger as the simulated workload does not saturate full A100 resources. 

\textit{VecMul (Decode) results expose different underlying architecture assumptions} between the model and the simulator: the AccelSim \texttt{n\_cluster} knob cuts the number of SMs, which reduces the available issue slots. Even with low arithmetic intensity, with fewer issue width the kernels cannot saturate DRAM bandwidth as there are not enough instructions in flight generating memory requests. The model, on the other hand, assumes enough issue width for high instruction parallelism. 
While AccelSim implies down-binning entire SMs and the model implies provisioning only compute resources, both correspond to valid product differentiation strategies. Such effect is less visible for FFT as it is so memory-bound that reducing the number of cores to a certain extent actually relieves memory contention and slightly improves performance (Figure~\ref{fig:contour_fft}). The effect does not show up in other two compute-bound workloads.

\textbf{Workload runtime validation.} Figure~\ref{fig:model_vs_sim_runtime} sweeps the dominant hardware knobs for each workload and compares model- and simulation-derived runtime, normalized to each curve's maximum value. The model and the simulator's derived runtimes match with an average of $5.7\%$ mean absolute deviation across four non-Decode workloads; the Decode curve's $26\%$ gap reveals the effect of the different underlying architecture assumptions described above. 


We use Tensor Core FLOPS for MatMul/VecMul and FP32 ALU for FFT/N-Body as compute ceilings. Further adjusting FLOPs-per-operation constants aligns absolute runtimes between model and simulation.


\subsection{Visualization of Workload Variations}
\label{sec:sweep_sw_workload}

From here, we switch from workload shapes used for AccelSim in Section~\ref{sec:model_validation} to larger, production-scale shapes. We show how the analytical model can quickly classify the hardware bottlenecks of a workload across different variations, which would require $O(N^4)$ (workload shape, and 3D hardware design space sweep) simulation runs. 

\begin{figure}[t]
    \centering
    \includegraphics[width=0.5\textwidth]{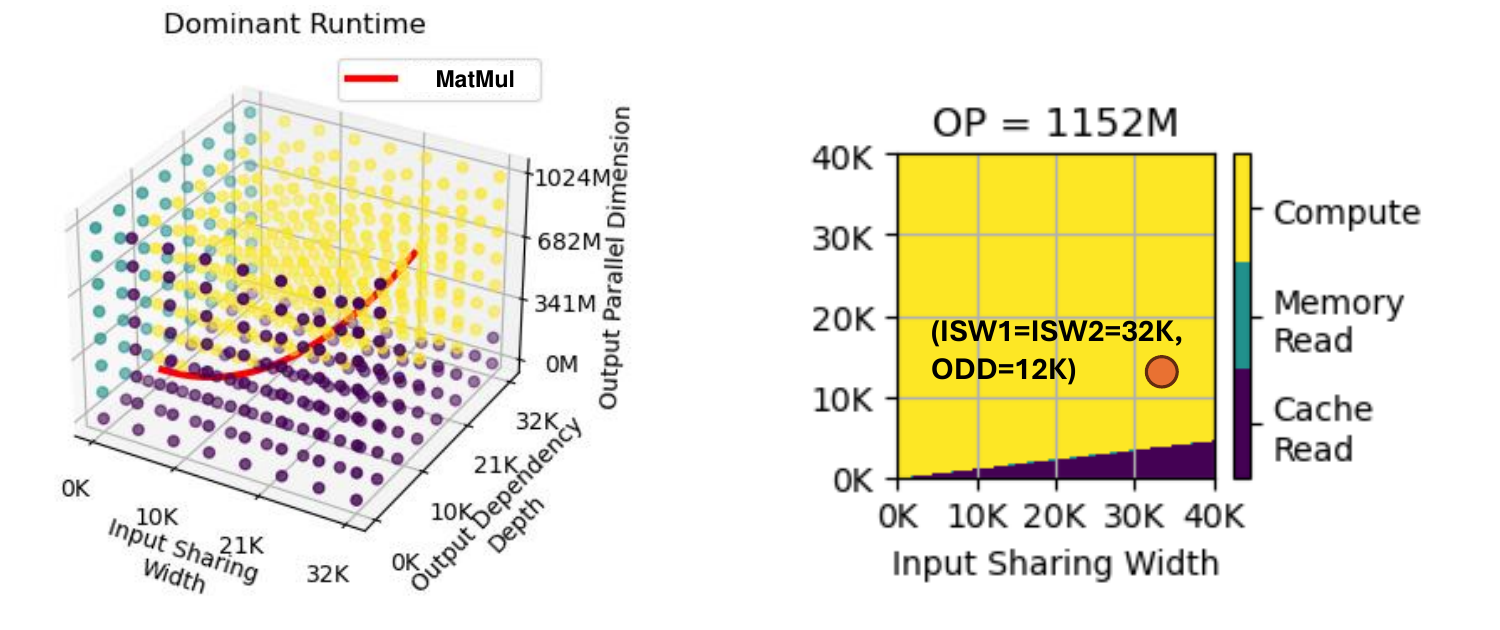}
    \caption{Dense MatMul bottleneck plot across software-parameter variations at modeled A100 configuration. The marker on the right panel shows GPT-3 prefill's QKV\_GEMM kernel size (described in Section~\ref{sec:design_implications}). MatMul is mostly compute-bound across the parameter space, and cache bandwidth-bound when Output Dependency Depth is small and Input Sharing Width is large.}
    \label{fig:llmprefill_3dto2d}
\end{figure}

Figure~\ref{fig:llmprefill_3dto2d} visualizes the 3D bottleneck space for dense MatMul on a modeled A100, as an example. To keep the parameter space tractable, we set $M{=}N$. Dense MatMul stays compute-bound across many realistic shapes, and secondarily cache bandwidth-bound when Output Dependency Depth is small (short reduction chains) and Input Sharing Width is large (heavy inter-SM sharing). GPT-3 prefill's QKV\_GEMM kernel marked on the right panel sits well into the compute-bound region.

This single plot replaces a heavy sweep of AccelSim simulations and confirms that the family of prefill workloads' compute and cache bottleneck signatures are consistent with common variations in $M$, $N$, $K$, and tile size. While not shown, we observe similar patterns for Vector Multiplication, FFT, and N-Body.

\subsection{Differentiation Design Implications}
\label{sec:design_implications}

Finally, we discuss hardware design implications derived from workload bottleneck analysis. Triple points for workloads point in different directions, so a chip tuned for one workload can naturally be at disadvantages for others with different directions. We walk through two case studies: single-workload differentiation (MatMul vs.\ FFT) and multi-workload constrained optimization (LLM inference vs.\ FFT). We use production-scale workload shapes:

\textbf{MatMul (Prefill).} We model GPT-3's QKV\_GEMM kernel, which is representative of most computation patterns in LLM serving, with Batch Size $=32$, Sequence Length $=1024$, and Embedding Dimension $=12288$, which maps to a dense MatMul with $M=\mathit{Batch}\cdot\mathit{SeqLen}=32{,}768$ and $N=K=12288$. Tile Size $\tau=128$ for both matrices, a common production tile size. The model predicts a compute-bound triple point consuming full FLOPS, 70\% cache bandwidth, and minimal DRAM bandwidth.

\textbf{VecMul (Decode).} Same QKV\_GEMM kernel as above, but with Batch Size $=1$ and tile size $1{\times}128$, so $M=1$ and $N=K=12288$. The model predicts a DRAM-bound triple point with minimal compute and $\sim 28\%$ cache bandwidth.

\textbf{FFT.} Input Size and Output Parallel Dimension both at $1.152$G elements to align with the output size of the Prefill MatMul, with $\mathit{IW}=\mathit{OD}=\log_2(N)=30$ and Tile Size $\tau=16$, an empirical value for reasonable cache locality under butterfly access patterns~\cite{cuFFT}. The model predicts a DRAM-bound triple point with $\sim 20\%$\ compute and moderate cache bandwidth.

\subsubsection{Single-Workload Differentiation}

The MatMul and FFT triple points point in nearly orthogonal directions: MatMul needs compute, FFT needs DRAM bandwidth.

\begin{figure}[t]
    \centering
    \includegraphics[width=0.5\textwidth]{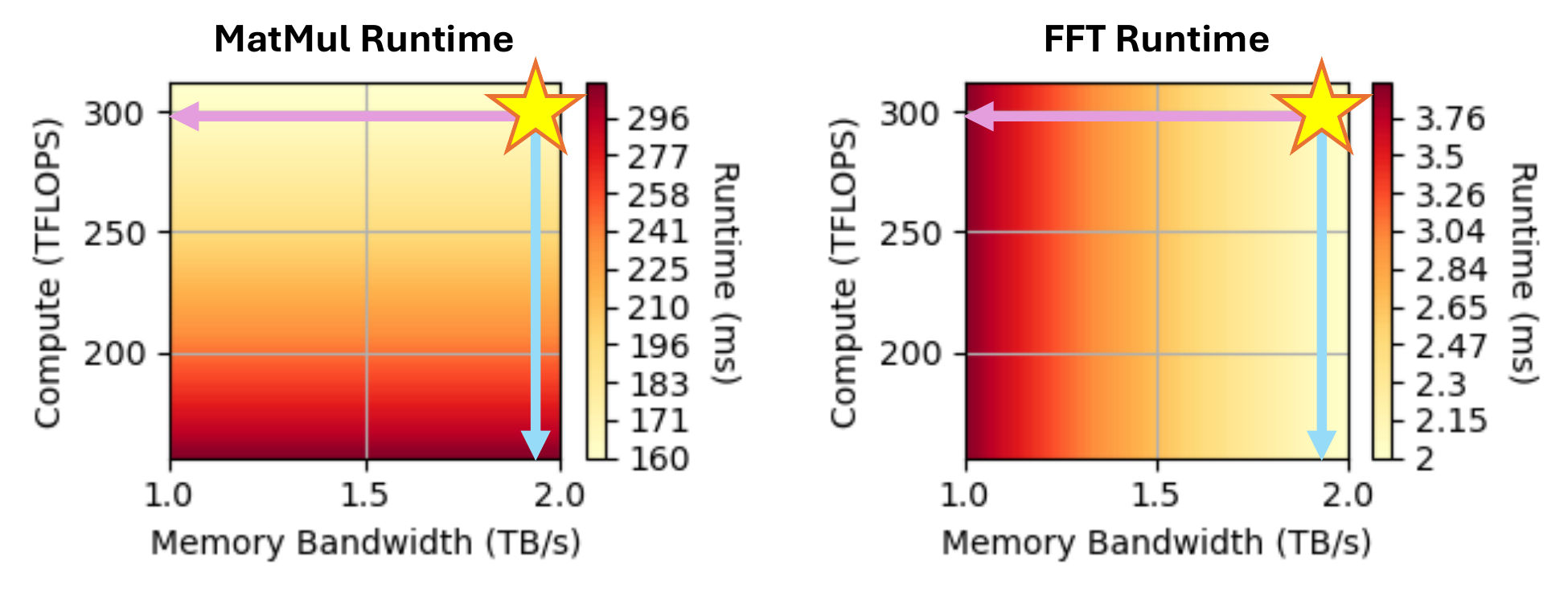}
    \caption{Runtime heatmap for dense MatMul vs.\ FFT (cache bandwidth fixed at $4.8$\,TB/s). The star marks A100 compute and memory bandwidth. Limiting compute (blue arrows) throttles MatMul without affecting FFT; limiting memory bandwidth (pink) throttles FFT without affecting MatMul.}
    \label{fig:prefill_vs_fft_heatmap}
\end{figure}

Figure~\ref{fig:prefill_vs_fft_heatmap} shows the joint design space at cache bandwidth $= 4.8$\,TB/s (sufficient for both workloads). Reducing compute (blue arrows) throttles MatMul while barely affecting FFT; reducing memory bandwidth (pink arrows) throttles FFT while barely affecting MatMul. A high-compute, low-memory-bandwidth chip therefore optimizes MatMul while limiting FFT, and the inverse design does the opposite. This is the basic Differential Architecture lever: two workloads with orthogonal triple-point directions can be separated cleanly by tuning the ratio of generic resources, with no workload-specific hardware needed.

\subsubsection{Composite-Workload Constrained Optimization}
\label{sec:multi_workload}

Real applications often span multiple kernels with different bottlenecks. To limit the performance of a composite workload, we need to throttle every component of it simultaneously while still optimizing a different application within the same hardware budget. We treat this as a constrained optimization and demonstrate it on representative LLM inference components (Prefill and Decode) vs.\ FFT with our analytical model.

We model Prefill as dense MatMul and Decode as Vector Multiplication, using the workload shapes described above. We derive inference performance by composing per-kernel runtimes for the critical Transformer components — QKV projection, attention, output projection, and the two FFN layers — with both Prefill and Decode primitives.

Prefill latency is measured by time-to-first-token (TTFT), bounded primarily by compute; Decode latency is the time-between-tokens (TBT), bounded primarily by memory bandwidth. Lower is better for both. Since there is an inherent trade-off between the two metrics, we throttle the composite workload with a single performance constraint, ${Best\_TTFT} * {Best\_TBT} > {Threshold}$ where $Threshold$ is an user-defined constant. The design must meet this constraint. 

\begin{figure}[t]
    \centering
    \includegraphics[width=0.4\textwidth]{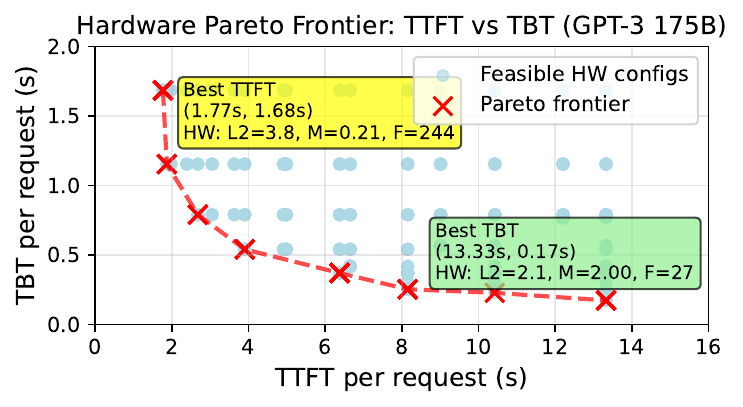}
    \caption{Pareto frontier of feasible hardware configurations satisfying $\mathit{TTFT} \cdot \mathit{TBT} > 2\,\text{sec}^2$. Upper-right design points throttle LLM inference while lower-left ones are excluded due to constrains. Product differentiation designs for other workloads can explore among the red marks on the boundary with the most available resources.}
    \label{fig:hardware_pareto}
\end{figure}

\begin{figure*}[t]
  \centering
  \subfloat[Cache BW fixed view.]{\includegraphics[width=0.32\textwidth]{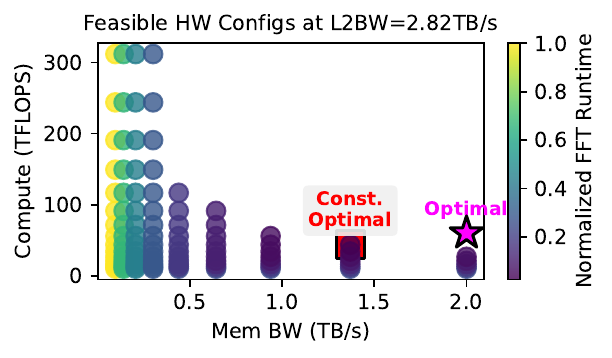}}\hfill
  \subfloat[Compute fixed view.]{\includegraphics[width=0.32\textwidth]{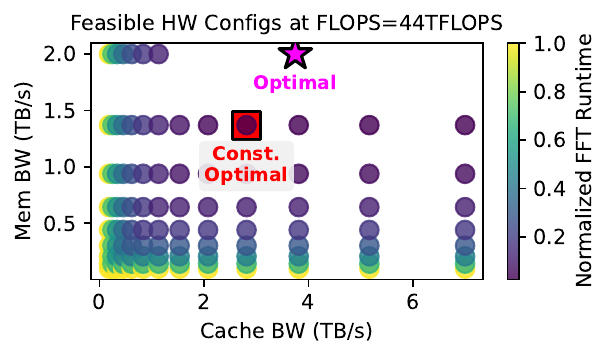}}\hfill
  \subfloat[Memory BW fixed view.]{\includegraphics[width=0.32\textwidth]{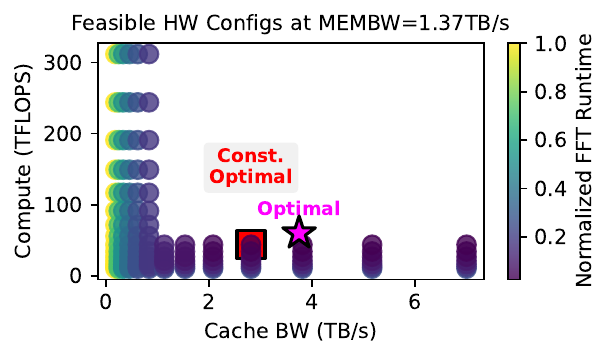}}
  \caption{FFT runtime over the constrained design space at $\mathit{TTFT} \cdot \mathit{TBT} > 2\,\text{sec}^2$. The unconstrained FFT-optimal design is excluded. The constrained optimal, labeled \textit{Const.\ Optimal}, sits at 40\% CacheBW, 14\% Compute and 68\% MemBW, with the best attainable FFT runtime $32\%$ slower than the unconstrained optimum.}
  \label{fig:pareto_surface_2e24}
\end{figure*}

Figure~\ref{fig:hardware_pareto} shows all feasible configurations at $Threshold = 2\,\text{sec}^2$. Worse overall performance is towards the upper right corner, and bottom left indicates good performance which we want to block. The red marks show the Pareto frontier, which are configurations with most available resources. The two ends of the Pareto curve correspond to compute-optimized designs (low TBT, high TTFT) and memory-optimized designs (low TTFT, high TBT). 

Among hardware configurations that limit LLM inference, some still deliver good performance for other workloads. We show how to identify the optimal hardware setup for FFT (memory-bound) when the design space has been reshaped by constraints that limit LLM inference. 

Figure~\ref{fig:pareto_surface_2e24} shows FFT runtime within the constrained design space. Each point on the plots represent a valid design point under LLM inference constraints, with color map indicating normalized FFT runtime. At this threshold the unconstrained FFT optimum falls outside the feasible region; the best attainable configuration within the LLM-throttled space is at 40\% cache bandwidth (2.82\,TB/s), 14\% compute (44\,TFLOPS), and 68\% memory bandwidth (1.37\,TB/s), with FFT runtime $32\%$ slower than the unconstrained optimum, but still the best chip we can design for FFT while throttling LLM inference.

Through this analysis we can design Differential Architecture chips that selectively throttle composite workloads while maintaining the best-attainable performance for other workloads, as long as their bottlenecks do not fully overlap.

\section{Cost-effective Manufacturing}
\label{sec:implementation}
\label{sec:implementation_down_binning_floorplan}
An application of Differential Architecture is creating product lines that target different workloads by taking advantage of die defects and binning.
Modern GPUs often have large die areas to provide ample compute units for parallel workloads.
The downside of large dies is they are more vulnerable to manufacturing defects, which reduces the expected die yields.
To ameliorate this, manufacturers can design dies with additional hardware resources to account for expected defects and bin dies accordingly to create multiple product lines from the same die.

However, na\"ively designing dies will lead to binned devices that perform the best on similar workloads, a common practice for existing, ad-hoc down-binning~\cite{product_binning}. Instead, manufacturers can scope die floor plans in advance for binned devices to naturally target products that work well for different workloads.

\begin{figure}[t]
    \centering
    \includegraphics[width=0.9\linewidth]{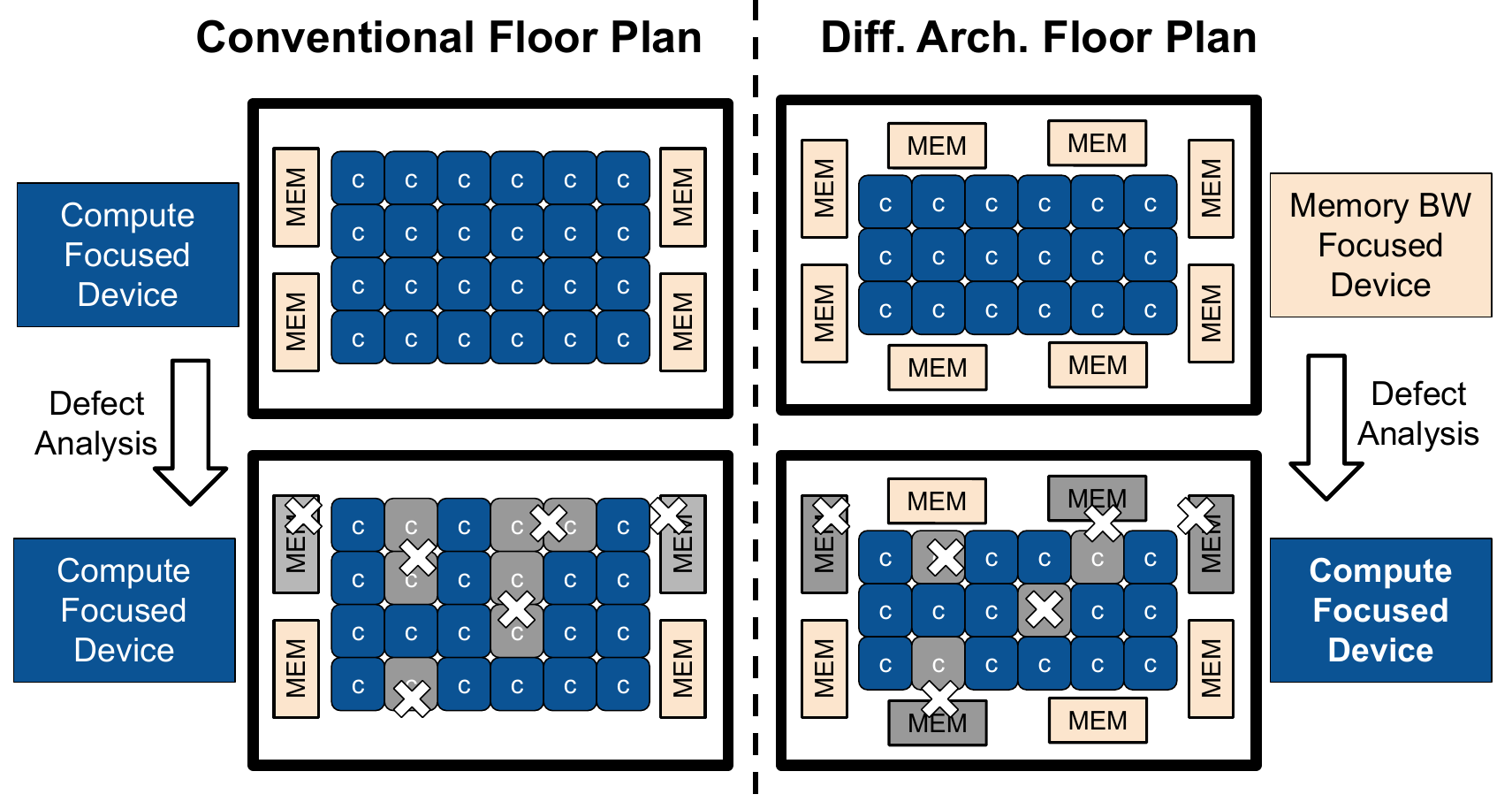}
    \caption{Differential Architecture aware floor planning allows flagship and down binned designs to target different workloads.}
    \label{fig:diffarch-aware-floorplan}
\end{figure}

When a foundry begins manufacturing a new process node, there is a ramp up phase where the foundry optimize their process so die defects are higher~\cite{IEEE2023IRDS_YIELD_ENHANCEMENT}.
With Differential Architecture in mind, chip designers can account for higher defect rates and start manufacturing earlier and create designs for different product segments. We show an example of building a compute-focused device and another memory-bandwidth-focused device: 
Figure~\ref{fig:diffarch-aware-floorplan} shows that we can produce fully functional dies as flagship memory bandwidth-focused devices; dies with defects on the memory PHYs can be down-binned to compute-focused ones. 

This approach is different than simply disabling functional hardware units to achieve the desired compute-to-memory ratio.
Since the conventional compute-focused design does not over-provision memory PHYs, a down binned, memory-focused design would underutilize functional compute units instead.

\begin{table}[t]
\centering
\caption{Device distributions with defect density = 2 cm$^2$}
\label{tab:defect-diffarch-dist}
  \caption*{(a) Na\"ive Device Distribution}
  \label{tab:naive-floorplan}
  \begin{tabular}{|c|c|c|}
    \hline
    \phantom{} & FLOPS Met & Not Met \\
    \hline
    Mem. BW Met & 6.9\% & 7.3\% \\
    \hline
    Not Met & 33.7\% & \textbf{48.1\%} \\
    \hline
  \end{tabular}

   \caption*{(b) Differential Architecture Distribution}
  \label{tab:diffarch-floorplan}
  \begin{tabular}{|c|c|c|}
    \hline
    \phantom{} & FLOPS Met & Not Met \\
    \hline
    Mem. BW Met & 15.4\% & 0.8\% \\
    \hline
    Not Met & \textbf{80.6\%} & 3.2\% \\
    \hline
  \end{tabular} 
\end{table}


Such design principles work the best for building two differentiated chips. Assume workload A needs over 100 TFLOPs/sec on MatMul performance, while workload B needs over 2 TB/s memory bandwidth.
Based on the A100's architecture, the device will require 35 compute cores and 5 HBM controllers/PHYs.
A na\"ive floor plan might lay out 38 cores and 6 HBM PHYs.
When manufacturing on a mature process (assuming 0.5 defects per cm$^2$), 96\% of devices will meet workload A's requirements and 63\% will meet workload B's.
If we want to start manufacturing earlier on a process node with high defect density (\textit{e.g.} 2 defects per cm$^2$ as in Table~\ref{tab:defect-diffarch-dist}(a)), the percentage of satisfactory devices decreases to 45\% and 14\% for workload A and B respectively, with 48\% of devices meeting neither performance target.

Table~\ref{tab:defect-diffarch-dist}(b) shows the distribution of floor planning 42 cores (which only adds an estimated 16 mm$^2$ die area at 7nm).
When manufacturing during high defect ramp up production, 96\% of devices now meet workload A's requirements.
However, 81\% of devices \textbf{only} meet workload A's requirements, which naturally creates differential architectures that limit workload B.
Furthermore,  3.2\% of devices met neither performance target.
By leveraging differential architecture, manufacturers can start fabricating earlier and market initial devices as compute-focused designs, and later produce memory-focused devices once the process matures.

\section{Conclusion}
\label{sec:conclusion}
GPU workloads have distinct demands on generic hardware resources, and this distinction can be measured, modeled, and used to guide product differentiation. We characterize ten representative GPU workloads on their demands of compute, DRAM bandwidth, and cache bandwidth, and identify each workload's \emph{triple point}: the minimal resource configuration that preserves close-to-original performance. An extended roofline analytical model, validated against AccelSim, avoids expensive design space search and directly derives the triple point for production workloads. Building on the characterization, we propose Differential Architecture, which elevates product differentiation to a first-class architectural design parameter. Case studies on constrained optimization for single and composite workloads, together with defect-aware floor planning, demonstrate that workload characterization can directly inform product-line design and improve manufacturing yield.

\section*{Acknowledgments}
This material is based on research sponsored by the Air Force Research Laboratory (AFRL) and Defense Advanced Research Projects Agency (DARPA) under agreement No. FA8650-18-2-7862. The U.S. Government is authorized to reproduce and distribute reprints for Governmental purposes notwithstanding any copyright notation thereon. The views and conclusions contained herein are those of the authors and should not be interpreted as necessarily representing the official policies or endorsements, either expressed or implied, of Air Force Research Laboratory (AFRL) and Defense Advanced Research Projects Agency (DARPA) or the U.S. Government. 

This material is based upon work supported by a Princeton SEAS Seed Grant and a Princeton SEAS Innovation Award.  The authors gratefully acknowledge financial support from the Princeton Laboratory for Artificial Intelligence’s AI$^2$ initiative.

We thank the members of the Princeton Parallel Group for their insightful discussions. 

We used generative AI tools (Claude Code and Cursor) to assist in generating the visualization plots, and Claude and ChatGPT for editing and language refinement.

\bibliographystyle{IEEEtranS}
\bibliography{reference}

\end{document}